\documentclass[pra,twocolumn,amsmath,amssymb,floatfix,reprint,footinbib,superscriptaddress,longbibliography,showkeys]{revtex4-2}%longbibliography
\usepackage{picinpar,graphicx}
\usepackage{braket}
\usepackage{amsmath}
\usepackage{graphicx}
\usepackage{epstopdf}
\usepackage{dcolumn}
\usepackage{booktabs}
\usepackage{graphicx}
\usepackage{mathrsfs}
\usepackage{mdwlist}
\usepackage{subfigure}
\usepackage{booktabs}
\usepackage{amsmath}
\usepackage{dsfont}
\usepackage{amstext}
\usepackage{amssymb}
\usepackage{amsbsy}
\usepackage{tabularx}
\usepackage{bbm}
\usepackage{amsthm}
\usepackage{graphicx}
\usepackage{textcomp}
\usepackage{multirow}
\usepackage{color}
\usepackage[colorlinks,citecolor=blue]{hyperref}
\definecolor{Dgreen}{RGB}{0, 100, 0}
\usepackage{url}
\usepackage[colorlinks]{hyperref}
\hypersetup{%
	plainpages=true,
	breaklinks=true,  %not default in dvips mode, so we must specify
	hypertexnames=false,  %not ideal, but needed when pagenums duplicate (`i' vs. `1')
	pageanchor=true,
	colorlinks=true,
	linkcolor={blue},
	citecolor={red},
	urlcolor={blue},
	anchorcolor={black}
}

\allowdisplaybreaks
\begin{document}
	
	\title{Joint Continuous–Discrete Variable Code for Correcting Oscillator and Qubit Errors}
	\author{Jia-Wen Yu}
	\affiliation{Fujian Key Laboratory of Quantum Information and Quantum Optics, College of Physics and Information Engineering, Fuzhou University, Fuzhou 350108, China}
	
	\author{Yexiong Zeng}
	\affiliation{Key Laboratory of Low-Dimensional Quantum Structures and Quantum Control of Ministry of Education, Department of Physics and Synergetic Innovation Center for Quantum Effects and Applications, Hunan Normal University, Changsha 410081, China}
	\affiliation{Quantum Information Physics Theory Research Team, Center for Quantum Computing, RIKEN, Wako-shi, Saitama 351-0198, Japan}
	
   \author{Ke-Xiong Yan}
   \affiliation{Fujian Key Laboratory of Quantum Information and Quantum Optics, College of Physics and Information Engineering, Fuzhou University, Fuzhou 350108, China}
   
   \author{Yiming Yu}
   \affiliation{Fujian Key Laboratory of Quantum Information and Quantum Optics, College of Physics and Information Engineering, Fuzhou University, Fuzhou 350108, China}

    \author{Ye-Hong Chen}
    \thanks{yehong.chen@fzu.edu.cn}
    \affiliation{Fujian Key Laboratory of Quantum Information and Quantum Optics, College of Physics and Information Engineering, Fuzhou University, Fuzhou 350108, China}
    \affiliation{Institute of Quantum Science and Technology, Yanbian University, Yanji 133002, China}
    \affiliation{Quantum Information Physics Theory Research Team, Center for Quantum Computing, RIKEN, Wako-shi, Saitama 351-0198, Japan}
    
	\author{Yan Xia}\thanks{xia-208@163.com}
    \affiliation{Fujian Key Laboratory of Quantum Information and Quantum Optics, College of Physics and Information Engineering, Fuzhou University, Fuzhou 350108, China}
    \affiliation{Institute of Quantum Science and Technology, Yanbian University, Yanji 133002, China}

	\date{\today}
	
	\begin{abstract}
		
Hybrid continuous–discrete variable architectures can combine the large Hilbert space of an oscillator with the controllability of qubits, but protecting both components against their native errors remains challenging. Here, we introduce a joint bosonic-qubit code that encodes one logical qubit in a displaced-Fock-state oscillator and two qubits. The qubit component makes the logical codewords exactly orthogonal at finite displacement, while appropriate choices of the oscillator parameters enable protection against single-photon loss and dephasing of the oscillator, as well as relaxation and dephasing of either qubit. We verify the error-correction conditions for these error channels and analyze the resulting logical noise, for which leakage is the dominant failure mechanism while logical bit- and phase-flip errors are strongly suppressed. Using Petz recovery under Markovian dissipation, we compare the code with previously proposed hybrid encodings. The joint code surpasses their corresponding break-even fidelities and exhibits pronounced advantages in regimes of unbalanced oscillator and qubit dissipation. These results establish a finite-parameter continuous–discrete variable encoding for protecting logical qubits against native errors in hybrid quantum systems.

	\end{abstract}
	
	\maketitle
	
\section{introduction}

Protecting quantum states from environmental noise and achieving quantum control are challenges in realizing quantum computing~\cite{RevModPhys.82.1155,RevModPhys.87.307,Acharya2023,doi:10.1126/science.1203329,Acharya2025}. Quantum error correction (QEC) protects quantum information by encoding a logical qubit redundantly in a larger Hilbert space. Common approaches use either multiple physical qubits or a higher dimensional bosonic mode, corresponding to discrete variable (DV) and continuous variable (CV) encodings, respectively~\cite{10.21468/SciPostPhysLectNotes.70,CAI202150,PhysRevLett.100.020502,PhysRevLett.131.050601,hr5f-lvy7}. DV and CV encodings possess distinct characteristics and advantages. In DV encoding, logical states are typically constructed from orthogonal discrete eigenstates, providing a well defined digital computational framework~\cite{Acharya2025,PhysRevA.86.032324,10.1063/1.1499754,Bell2014}. As one of the most mature approaches to QEC, qubit encodings enable reliable error suppression but generally require a large number of physical qubits to encode one logical qubit, resulting in substantial resource overhead. In contrast, bosonic encodings exploit the larger Hilbert space available per physical mode compared to discrete, typically two-level, systems, providing intrinsic redundancy that can be harnessed for QEC~\cite{CAI202150,mirrahimi2014dynamically,PhysRevA.97.032346,h6rv-hz81,albert_2025}. However, bosonic encoding typically requires highly excited states and involves more challenging control techniques, often relying on complex nonlinear processes, higher-order interactions, and auxiliary qubits for joint manipulation~\cite{PhysRevApplied.23.034060,pd9x-85f8,Xu2026,PhysRevLett.132.150607}. 

To combine the large Hilbert space of bosonic modes with the well established control techniques of discrete level quantum systems, hybrid DV and CV systems have attracted considerable interest~\cite{Andersen2015,4rf7-9tfx,photonics9060368,LeJeannic:18}.

In contrast to concatenated CV-DV architectures, directly hybridizing bosonic and qubit degrees of freedom within the same physical layer can provide a natural route to quantum information processing in platforms where these degrees of freedom are already coupled, such as transmon-cavity systems in superconducting circuits~\cite{GU20171,vwrv-x1kr,Liu2026} and spin-motion systems in trapped ions~\cite{10.1063/1.5088164,doi:10.1126/sciadv.1601540}. Specifically, in the construction of fault-tolerant logical qubits, hybrid bosonic-qubit encoding can introduce a qubit component to ensure the strict orthogonality of the logical basis, while the bosonic component can be further optimized to support other quantum technologies~\cite{PRXQuantum.5.030322,cho2026autonomous}. This hybrid strategy simultaneously alleviates the large resource overhead of purely qubit codes and the imperfect orthogonality of some purely bosonic encodings. However, it remains an open problem to design a hybrid code structure that combines the complementary advantages of bosonic and qubit components, corrects errors from both parts, and avoids reliance on highly excited bosonic modes.

In this work, we introduce a joint bosonic-qubit code that encodes one logical qubit in a displaced-Fock-state oscillator and two qubits. The code is designed to correct single-photon loss and dephasing of the oscillator, together with qubit relaxation and dephasing errors. The construction combines complementary features of the two types of encodings. The qubit component ensures exact orthogonality of the logical codewords and enables simultaneous correction of single-photon loss and dephasing errors in the bosonic component. Conversely, the bosonic component enables simultaneous correction of single-qubit relaxation and dephasing errors when the displacement parameter and the Fock state number are chosen properly.

We then analyze the action of external errors on the logical subspace and compare the joint code with representative encoding schemes, including purely bosonic codes, purely qubit based codes, and previous hybrid codes. The comparison reveals a distinctive feature of the joint code: the dominant failure mechanism is leakage out of the code space, while logical bit- and phase-flip errors are strongly suppressed. In the short time limit, the corresponding logical error probabilities of the joint code vanish.

Using Petz recovery under Markovian dissipation, the average fidelity of the joint code exceeds the break-even points of both purely bosonic and purely qubit based encodings. It is also substantially higher than the fidelities of previously proposed hybrid codes. Moreover, in the presence of unequal dissipation probabilities in the bosonic and qubit components, the joint code can achieve substantial gains. These results demonstrate the advantage of the joint code under unbalanced dissipation and highlight the potential of joint bosonic-qubit encodings for QEC.

\section{Joint codewords}
We propose a code constructed from a single-mode cavity and two qubits, referred to as the joint bosonic-qubit (JBQ) code. The logical codewords are defined as
\begin{align}
	|0_{L}\rangle &= \frac{1}{2} \left[ \left( \hat{D}(\alpha_1)|n\rangle|+-\rangle_x - \hat{D}(-\alpha_1)|n\rangle|-+\rangle_x \right) \right. \nonumber\\
	&\quad \left. - i \left( \hat{D}(i\alpha_1)|n\rangle|++\rangle_x - \hat{D}(-i\alpha_1)|n\rangle|--\rangle_x \right) \right], \nonumber\\
	|1_{L}\rangle &= \frac{1}{2} \left[ \left( \hat{D}(\alpha_1)|n\rangle|+-\rangle_x - \hat{D}(-\alpha_1)|n\rangle|-+\rangle_x \right) \right. \nonumber\\
	&\quad \left. + i \left( \hat{D}(i\alpha_1)|n\rangle|++\rangle_x - \hat{D}(-i\alpha_1)|n\rangle|--\rangle_x \right) \right],
	\label{code}
\end{align}
where $\hat{D}(\beta)=\exp(\beta \hat{a}^{\dagger}-\beta^{*}\hat{a})$ is the displacement operator with $\alpha_1 = \alpha_0(-1+i)$, $|n\rangle$ denotes a Fock state, and $|\pm\rangle_x$ denote the eigenstates of the qubit Pauli operator $\hat{\sigma}_x$. By introducing a qubit degree of freedom into the code structure, the logical codewords become fully orthogonal for any finite $\alpha_1$, thereby eliminating the intrinsic errors arising from the overlap of coherent states. In Appendix~\ref{app:A}, we discuss a potential scheme for logical state generation using deep reinforcement learning.

To analyze the QEC capability of the JBQ code, we first construct the set of error operators. Without loss of generality, we consider the system coupled to Markovian baths, such that its dynamics are governed by the Lindblad master equation
\begin{align}
	\frac{d\hat{\rho}}{dt} &= \frac{\kappa_{1}}{2}\mathcal{D}[\hat{a}]\hat{\rho}
	+ \frac{\kappa_{2}}{2}\mathcal{D}[\hat{a}^{\dagger}\hat{a}]\hat{\rho} \nonumber\\
	&\quad + \sum_{i=1}^{2} \left[
	\frac{\kappa_{3}}{2}\mathcal{D}[\hat{\sigma}_{-,i}]\hat{\rho}
	+ \frac{\kappa_{4}}{2}\mathcal{D}[\hat{\sigma}_{z,i}]\hat{\rho}
	\right],
	\label{master}
\end{align}
where $\kappa_{a}$ ($a=1,2,3,4$) are the dissipation rates corresponding to different channels, and $\mathcal{D}[\hat{O}]\hat{\rho} = 2\hat{O}\hat{\rho}\hat{O}^{\dagger} - \hat{O}^{\dagger}\hat{O}\hat{\rho} - \hat{\rho}\hat{O}^{\dagger}\hat{O}$ denotes the Lindblad superoperator, $\hat{a}^\dagger(\hat{a})$ are the creation (annihilation) operators, and $\hat{\sigma}_{-,i}$ is the relaxation operator of qubit $i$.

For a sufficiently short correction interval $\tau$, we expand the
noise channel to first order in time, retaining only the no-jump
and single-jump contributions. Higher-order terms are assumed to
be negligible on the relevant code and error states.
The resulting approximate Kraus representation is
$\hat{\rho}(t+\tau)\approx
\sum_j \hat{A}_j\hat{\rho}(t)\hat{A}_j^\dagger$
~\cite{10.21468/SciPostPhysLectNotes.70}.
The Kraus operators are given by
\begin{align}
	\hat{A}_1 &\approx \sqrt{\kappa_1 \tau} \hat{a},\quad \hat{A}_2 \approx \sqrt{\kappa_2 \tau} \hat{a}^\dagger \hat{a}\nonumber\\
	\hat{A}_{3,i} &\approx \sqrt{\kappa_3 \tau} \hat{\sigma}_{-,i}, \quad \hat{A}_{4,i} \approx \sqrt{\kappa_4 \tau} \hat{\sigma}_{z,i} \quad(i=1,2), \nonumber\\
	\hat{A}_5 &\approx \hat{I} - \tau \left( \frac{\kappa_1}{2} \hat{a}^\dagger \hat{a} + \frac{\kappa_2}{2} (\hat{a}^\dagger \hat{a})^2 \right. \nonumber\\
	&\quad \left. + \frac{\kappa_3}{2} \sum_{i=1}^{2} \hat{\sigma}_{+,i}\hat{\sigma}_{-,i} + \kappa_4 \hat{I} \right).
	\label{kraus}
\end{align}
Consequently, the error set accounting for single-photon loss, dephasing, single-qubit relaxation and single-qubit dephasing can be represented as $\mathcal{O} = \{\hat{I}, \hat{a}, \hat{a}^\dagger\hat{a},(\hat{a}^\dagger \hat{a})^{2}, \hat{\sigma}_{-,1}, \hat{\sigma}_{-,2}, \hat{\sigma}_{z,1}, \hat{\sigma}_{z,2} \}$. Note that we consider two qubits coupled to independent baths and assume identical dissipation rates for simplicity.  

Next, we examine the Knill--Laflamme (KL) criterion for the error operator set $\mathcal{O}$. The KL condition reads
$\langle \mu_{L} | \hat{E}^{\dagger}_{l} \hat{E}_{k} | \nu_{L} \rangle = C_{lk}\delta_{\mu \nu}$~\cite{PhysRevLett.84.2525,RevModPhys.87.307}, where the elements $C_{lk}$ form a Hermitian matrix, $|\mu_{L}\rangle$ and $|\nu_{L}\rangle$ denote the logical codewords, and $\hat{E}_{k}, \hat{E}_{l} \in \mathcal{O}$ are the error operators.
Here, we focus on native errors in the bosonic and qubit components and analyze them separately. We first consider the bosonic error set $\{\hat{I}, \hat{a}, \hat{a}^{\dagger}\hat{a}, (\hat{a}^{\dagger}\hat{a})^{2}\} \subset \mathcal{O}$. For the code in Eq.~\eqref{code}, the conditions
$\langle 0_{L} | \hat{E}_l^\dagger \hat{E}_k | 1_{L} \rangle = 0,\langle 0_{L} | \hat{E}_l^\dagger \hat{E}_k | 0_{L} \rangle-\langle 1_{L} | \hat{E}_l^\dagger \hat{E}_k | 1_{L} \rangle = 0$ are exactly satisfied, since the qubit component preserves the orthogonality of the logical codewords, while the bosonic component possesses the same displacement amplitude $|\alpha_1|^2$. Consequently, the JBQ code can perfectly correct the combined single-photon loss and dephasing error channels. We next consider the qubit error set $\{\hat{I},\hat{\sigma}_{-,1}, \hat{\sigma}_{z,1}\}\subset \mathcal{O}$ (focusing on qubit 1, as the analysis for qubit 2 is analogous). It is straightforward to show that
$\langle 0_{L} | \hat{\sigma}_{\pm,1} | 1_{L} \rangle = 0$ and
$\langle 0_{L} | \hat{\sigma}_{\pm,1} | 0_{L} \rangle
=
\langle 1_{L} | \hat{\sigma}_{\pm,1} | 1_{L} \rangle$.
The KL criterion is therefore satisfied for $\hat{\sigma}_{\pm,1}$. The remaining nonzero terms are
\begin{figure}
	\centering
	\includegraphics[scale=0.51]{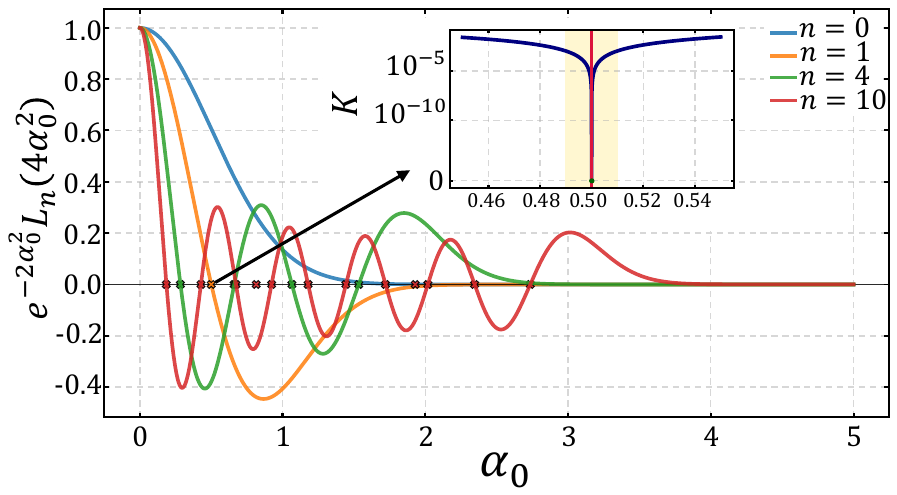}
	\caption{Dependence of the dominant factor $e^{-2\alpha_0^2}L_n(4\alpha_0^2)$ in $\mathrm{Re}(c)$ and $\mathrm{Im}(c)$ on the displacement parameter $\alpha_{0}$. For $n>0$, the Laguerre polynomial $L_n(4\alpha_0^2)$ has zeros, whose number increases with the Fock state number $n$. At the zeros satisfying $L_n(4\alpha_0^2)=0$, the KL condition in Eq.~\eqref{KL_sigma_z} is exactly satisfied. In the inset we show $K=|\mathrm{Re}(c)|^2+|\mathrm{Im}(c)|^2$.}
	\label{fig1}
\end{figure}
\begin{align}
	&\langle 0_{L} | \hat{\sigma}_{z,1} | 1_{L} \rangle
	= -i\,\mathrm{Re}(c), \nonumber\\
	&\langle 0_{L} | \hat{\sigma}_{z,1} | 0_{L} \rangle
	-\langle 1_{L} | \hat{\sigma}_{z,1} | 1_{L} \rangle
	= 2\,\mathrm{Im}(c), \nonumber\\
	&\langle 0_{L} | \hat{\sigma}_{-,1}^{\dagger}\hat{\sigma}_{-,1} | 1_{L} \rangle
	= -\frac{i}{2}\,\mathrm{Re}(c), \nonumber\\
	&\langle 0_{L} | \hat{\sigma}_{-,1}^{\dagger}\hat{\sigma}_{-,1} | 0_{L} \rangle
	-\langle 1_{L} | \hat{\sigma}_{-,1}^{\dagger}\hat{\sigma}_{-,1} | 1_{L} \rangle
	= \mathrm{Im}(c),
	\label{KL_sigma_z}
\end{align}
where
\begin{align}
	c
	&=
	\langle n|\hat{D}^{\dagger}(\alpha_1)\hat{D}(i\alpha_1)|n\rangle
	\nonumber\\
	&=
	e^{-2\alpha_0^2}
	e^{2i\alpha_0^2}
	L_n(4\alpha_0^2),
\end{align}
and $L_n(x)$ denotes the Laguerre polynomial. All remaining nonzero terms contain the exponential factor $e^{-2\alpha_0^2}$ and the Laguerre polynomial $L_n(4\alpha_0^2)$. Once the Fock number $n$ of the bosonic component is fixed, the corresponding $\alpha_0$ can be chosen such that $L_n(4\alpha_0^2)=0$, as shown in Fig.~\ref{fig1}. Under this condition, the KL criterion is exactly satisfied for the qubit dephasing error $\hat{\sigma}_{z,1}$, with $\hat{\sigma}_{-,1}^{\dagger}\hat{\sigma}_{-,1}=(\hat{I}+\hat{\sigma}_{z,1})/2$. The JBQ code can therefore simultaneously correct qubit relaxation $\hat{\sigma}_{-,1}$ and dephasing errors $\hat{\sigma}_{z,1}$. 

The above analysis demonstrates the distinctive feature of the JBQ code. By introducing the qubit degree of freedom, the logical codewords can simultaneously correct single-photon loss and dephasing errors. Moreover, through the introduction of the bosonic component, qubit relaxation and dephasing errors can be completely corrected by properly choosing the photon number $n$ and $\alpha_{0}$ of the bosonic part. In this way, the complementary error correction capabilities of the qubit and bosonic components are combined. Next, we compare the JBQ code with some other QEC codes, including multi-qubit codes~\cite{10.21468/SciPostPhysLectNotes.70}, bosonic codes~\cite{CAI202150,mirrahimi2014dynamically} and hybrid codes (the structures of two hybrid codes: a coherent state oscillator with a qubit and a cat state oscillator with a qubit. Hereafter, these codes are abbreviated as 1C1Q and 1CAT1Q, respectively)~\cite{cho2026autonomous,PRXQuantum.5.030322}. The detailed expressions for these codewords are given in Table~\ref{table} of Appendix~\ref{app:B}.

 As shown in Fig.~\ref{fig2}, the two-component cat code (2-CAT) and four-component cat (4-CAT) code exhibit limited error-correction capability against dephasing errors $\{\hat{a}^\dagger \hat{a},(\hat{a}^\dagger \hat{a})^{2}\}$, and both bosonic codes require either large or specially chosen values of $\alpha$ to maintain orthogonality. The two-qubit repetition (REP-Q) encoding does not satisfy the KL conditions for correcting single-qubit relaxation errors. Other hybrid coding protocols perform well against bosonic errors but cannot correct qubit errors. In contrast, although the JBQ code requires additional physical qubits, it can completely correct errors acting on any individual physical component. In addition, as shown in Fig.~\ref{fig8}, we analyze the KL conditions of the JBQ code for all pairs of error operators in the considered error set $\mathcal{O}$. The results show that the JBQ code satisfies the KL conditions for individual component errors and remains correctable for most mixed bosonic and qubit error combinations, demonstrating its strong error correction capability.

	\begin{figure}
	\centering
	\includegraphics[scale=0.68]{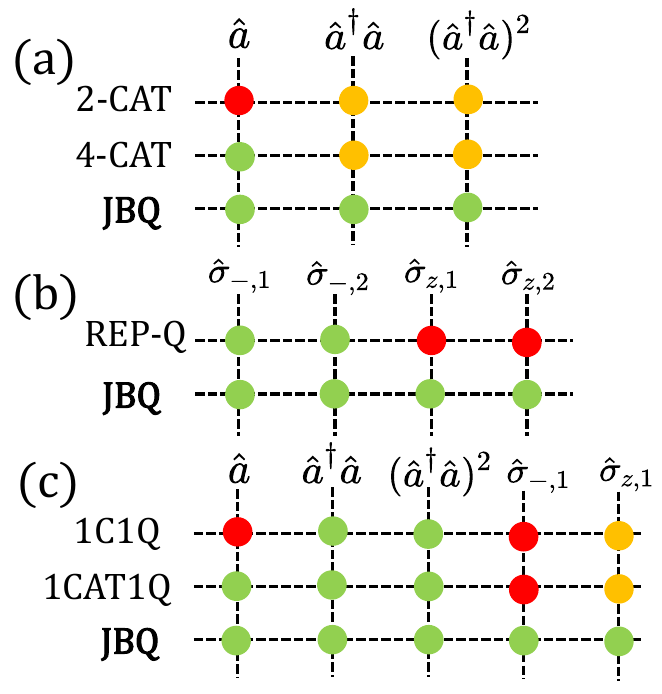}
	\caption{(a)–(c) Comparison of the error correction capabilities of different logical codewords. Red dots indicate that the codewords do not satisfy the KL conditions for the corresponding errors. Orange dots indicate that the conditions are satisfied only approximately in the limit $\alpha\to\infty$. Green dots indicate that the conditions are satisfied for finite parameter values.}
	\label{fig2}
\end{figure}
\begin{figure}
	\centering
	\includegraphics[scale=0.52]{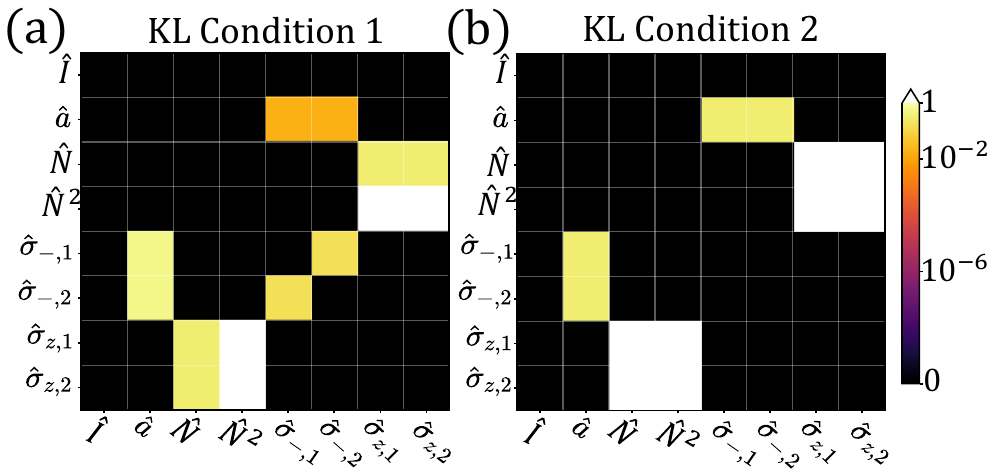}
	\caption{(a)-(b) KL condition analysis of the JBQ code for all error combinations. KL condition 1 corresponds to $\langle 0_{L} | \hat{E}_l^\dagger \hat{E}_k | 1_{L} \rangle$, and KL condition 2 corresponds to $\langle 0_{L} | \hat{E}_l^\dagger \hat{E}_k | 0_{L} \rangle-\langle 1_{L} | \hat{E}_l^\dagger \hat{E}_k | 1_{L} \rangle$. For visualization, matrix elements smaller than $10^{-10}$ are set to 0, while those larger than 1 are set to 1. Black blocks indicate satisfaction of the corresponding KL condition, whereas white blocks indicate violation. The parameters of the JBQ code are chosen as $n=1$ and $\alpha_{0}=0.5$.}
	\label{fig8}
\end{figure}
	\begin{figure}
	\centering
	\includegraphics[scale=0.50]{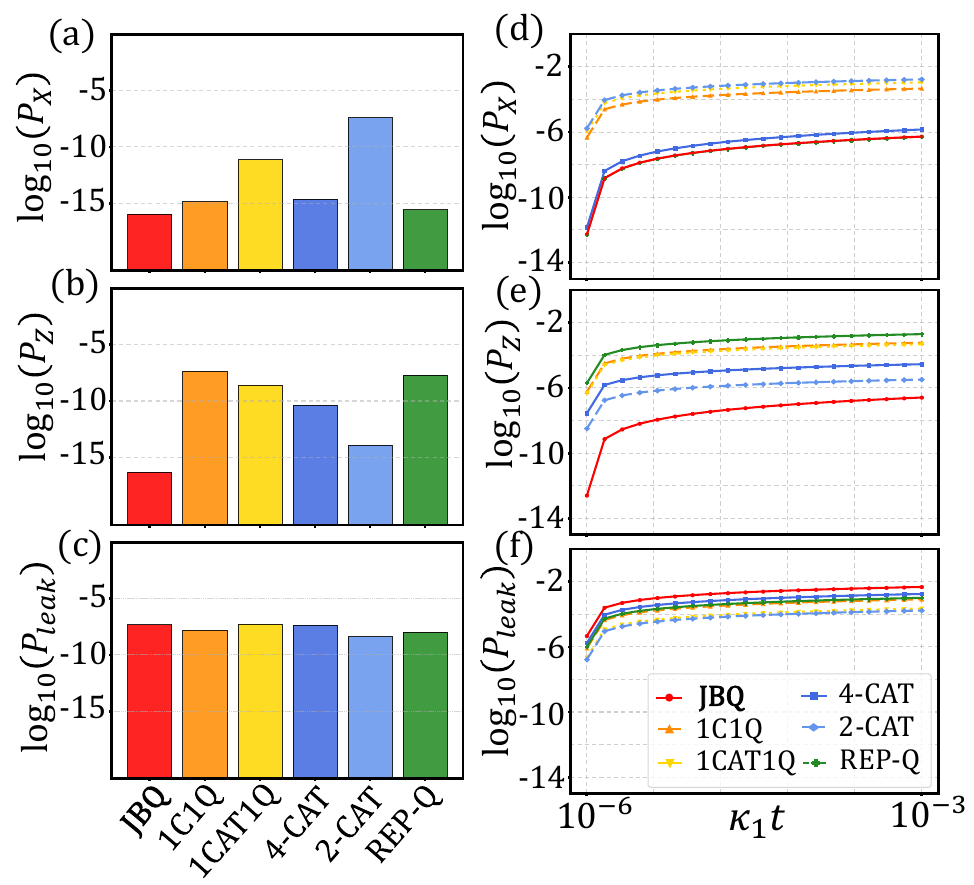}
	\caption{Probabilities of logical $X$ errors, logical $Z$ errors, and leakage errors for different codewords. Panels (a), (b), and (c) show the results under the short-time evolution. For the JBQ code, the logical $X$ and $Z$ error probabilities vanish in this regime, leaving leakage as the only remaining error contribution. Panels (d), (e), and (f) show the corresponding probabilities obtained from the master equation evolution over longer times. Although higher order error processes gradually generate finite logical $X$ and $Z$ error probabilities for the JBQ code, these probabilities remain lower than those of the other codewords over the considered time range. The leakage probability increases with the evolution time and constitutes the dominant error contribution of the JBQ code. The parameters are chosen as $\alpha_{0}=0.5$ for the JBQ code with $n=1$, and $\alpha=2$ for the 2-CAT, 4-CAT, 1C1Q, and 1CAT1Q codes. The decay parameters are set to $\kappa_{2}\tau=0.1\kappa_{1}\tau$ and $\kappa_{1}\tau=\kappa_{3}\tau=\kappa_{4}\tau=10^{-8}$ for panels (a), (b), and (c).}
	\label{fig3}
\end{figure}

\section{Logical Error and Leakage Analysis}

When errors induced by the interaction between the system and the environment act on the logical code states, the main effects can be described as logical qubit bit-flip (logical $X$) error, logical phase-flip (logical $Z$) error, and leakage error~\cite{PhysRevA.86.032324,PhysRevA.97.032346}. Once a logical $X$ or $Z$ error occurs, the encoded logical information can no longer be reliably identified within the current code space~\cite{PhysRevLett.84.2525,Nielsen_Chuang_2010,gottesman1997stabilizer}. Logical $X$ and $Z$ errors may be further suppressed by increasing the code distance~\cite{10.1063/1.1499754,Acharya2023,Acharya2025}, concatenating codes~\cite{cho2026autonomous,PhysRevA.66.032304}, or employing higher-level fault-tolerant architectures. In contrast, although leakage errors are also challenging to correct completely, they can in principle be detected and corrected within the present coding layer through appropriate measurements and recovery operations~\cite{PhysRevA.88.042308,Miao2023,McEwen2021}.

Now we introduce the logical error probabilities and leakage probability~\cite{Nielsen_Chuang_2010},
\begin{align}
	P_X &=\frac{1}{2}\left[\mathrm{Tr}\!\left(\mathcal{E}(\hat{\rho}_{0L})\hat{\rho}_{1L}\right)
	+\mathrm{Tr}\!\left(\mathcal{E}(\hat{\rho}_{1L})\hat{\rho}_{0L}\right)
	\right], \nonumber\\
	P_Z &=\frac{1}{2}\left[\mathrm{Tr}\!\left(\mathcal{E}(\hat{\rho}_{+L})\hat{\rho}_{-L}\right)
	+\mathrm{Tr}\!\left(\mathcal{E}(\hat{\rho}_{-L})\hat{\rho}_{+L}\right)
	\right], \nonumber\\
	P_{\mathrm{leak}}
	&=
	1-\frac{1}{4}
	\sum_{\hat{\rho}'}
	\mathrm{Tr}\!\left(
	\mathcal{E}(\hat{\rho}')\hat{\Pi}_{\mathcal C}
	\right),
	\nonumber\\
	\hat{\rho}_{\pm L}
	&=
	\frac{1}{2}
	\Big[
	\hat{\rho}_{0L}
	+\hat{\rho}_{1L}
	\pm
	\big(
	|0_L\rangle\langle 1_L|
	+
	|1_L\rangle\langle 0_L|
	\big)
	\Big],
	\nonumber\\
	\hat{\rho}'
	&\in
	\{
	\hat{\rho}_{0L},
	\hat{\rho}_{1L},
	\hat{\rho}_{+L},
	\hat{\rho}_{-L}
	\},
	\label{logical_error}
\end{align}
where $\hat{\rho}_{0L}=|0_L\rangle\langle0_L|$ and
$\hat{\rho}_{1L}=|1_L\rangle\langle1_L|$ are the logical basis states,
$\hat{\Pi}_{\mathcal C}=\hat{\rho}_{0L}+\hat{\rho}_{1L}$ is the projector onto the code space,
and $\mathcal{E}(\cdot)$ describes the dissipative channel.

For sufficiently short evolution times, single-error processes dominate
over multiple-error processes. In this regime, the dissipative dynamics
can be approximated by
$\mathcal{E}(\cdot)\approx
\sum_j \hat{A}_j(\cdot)\hat{A}_j^\dagger$,
where the Kraus operators $\hat{A}_j$ account for the no-jump
and single-jump contributions. For the 2-CAT code, increasing the displacement parameter $\alpha$ can significantly suppress the logical $Z$ error probability, but simultaneously increases the logical $X$ error probability. The 4-CAT code does not exhibit logical $X$ errors, and increasing $\alpha$ can further suppress logical $Z$ errors; however, it also enhances the probability of leakage errors. REP-Q codes and hybrid codes~\cite{PRXQuantum.5.030322,cho2026autonomous} likewise exhibit a strong noise bias, where one type of logical error occurs with much higher probability than the other, while leakage errors still remain unavoidable. In contrast, for the JBQ code, the logical $X$ and $Z$ error probabilities vanish within the short-time approximation, leaving only leakage errors, as shown by the short-time master-equation evolution in Figs.~\ref{fig3}(a)--\ref{fig3}(c) (detailed calculations of the logical error rates for the above codes are provided in Appendix~\ref{app:B}).

To further examine whether leakage remains the dominant error mechanism in the JBQ code beyond the short time regime, we simulate the evolution governed by the master equation over longer times. The corresponding numerical results are shown in Figs.~\ref{fig3}(d)--\ref{fig3}(f). Because of higher order error processes, including mixed bosonic and qubit errors generated during the master equation evolution, the logical $X$ and $Z$ error probabilities of the JBQ codewords increase over time. However, compared with other codewords, the JBQ codewords still exhibit logical $X$ and $Z$ error probabilities much lower than the leakage probability (at $\kappa_{1}t=0.001$, the logical $X$ and $Z$ error probabilities are approximately $10^{4}$ times lower than the leakage probability). Therefore, the recovery of the JBQ code can focus on leakage errors. For example, leakage can be detected by a joint code space measurement with an auxiliary qubit,
\begin{align}
	\hat{\mathcal{M}} = \hat{\Pi}_{\mathcal C} \otimes \hat{I}_a + (\hat{I}-\hat{\Pi}_{\mathcal C})\otimes \hat{{X}}_a,
\end{align}
where $\hat{{X}}_a$ represents the bit flip operation on the auxiliary qubit. If the auxiliary qubit is initially prepared in the ground state $|g\rangle_{a}$, a leakage event of the logical qubit flips the auxiliary qubit to $|e\rangle_{a}$. Otherwise, the auxiliary qubit remains in the ground state. Thus, leakage can be identified by measuring the auxiliary qubit without destroying the structure of the logical state. In practice, this measurement can be approximately implemented by combining cavity-state checks~\cite{Ofek2016,Heeres2017,Eickbusch2022}, qubit $x$-basis correlation checks~\cite{Bultink2020,Andersen2019}, and cavity--qubit correlation checks~\cite{Wang2022,PhysRevLett.122.080502}. Detectable leakage errors have also been discussed in experiments and may offer potential advantages for fault-tolerant quantum computing~\cite{PhysRevLett.132.180601,Teoh2023,Chou2024}.

\section{near-optimal recovery}

After analyzing the effects of errors, we next study the recovery performance of the JBQ codewords by applying recovery operations and evaluating the resulting average fidelity. For convenience of comparison, we employ the Petz recovery map for all codewords. The Petz recovery map is known to be near-optimal when the code approximately satisfies the KL conditions. We use it to assess the recovery performance of each code. It is given by~\cite{10.1063/1.1459754,PhysRevA.81.062342}
\begin{align}
	\mathcal{R}_{p}(\cdot) = \hat{\eta}^{1/2}\mathcal{E}^\dagger \left[ \mathcal{E}(\hat{\eta})^{-1/2} (\cdot)\mathcal{E}(\hat{\eta})^{-1/2} \right]\hat{\eta}^{1/2},
\end{align}
where $\hat{\eta}={\hat{\Pi}_{\mathcal{C}}}/{\mathrm{Tr}(\hat{\Pi}_{\mathcal{C}})}$ is the reference state and $\mathcal{E}$ denotes the error channel. To ensure that the recovery map $\mathcal{R}_{p}(\cdot)$ is trace preserving, we represent the error channel using the Liouvillian superoperator $\mathcal{L}$,
\begin{align}
	\frac{d\hat{\rho}}{dt}=\mathcal{L}(\hat{\rho}), \qquad \mathcal{E}(\cdot)=e^{\mathcal{L}t}(\cdot).
\end{align}
The recovered state is then given by $\hat{\rho}_{\mathcal{R}}=\mathcal{R}_{p}[\mathcal{E}(\hat{\rho}_{0})]$, where $\hat{\rho}_{0}$ denotes the initial state.
	\begin{figure}
	\centering
	\includegraphics[scale=0.8]{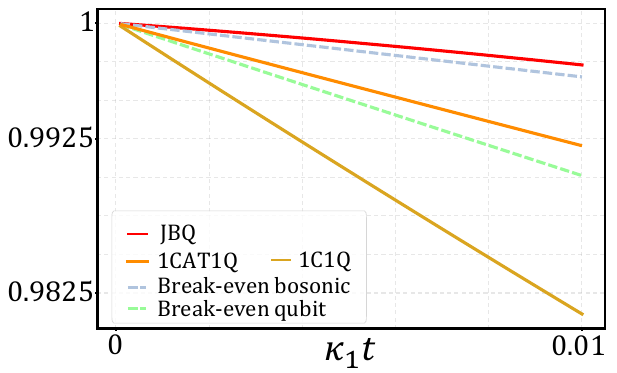}
	\caption{Average fidelities of the JBQ code after Petz recovery, compared with the break-even fidelities of the unprotected bosonic and qubit references and the recovery fidelities of other hybrid encodings. The JBQ code achieves the highest recovery fidelity among the considered codewords and substantially outperforms the previously proposed hybrid coding schemes. The parameters are chosen as $\alpha_{0}=0.5$ for the JBQ code with $n=1$, and $\alpha=1$ for the 1C1Q and 1CAT1Q codes. The decay parameters are set to $\kappa_{2}t=0.1\kappa_{1}t$ and $\kappa_{1}t=\kappa_{3}t=\kappa_{4}t$. }
	\label{fig6}
\end{figure}

Next, we consider an initial state
\begin{align}
	|\Phi\rangle = \cos(\theta)\, |0_{L}\rangle + \sin(\theta)e^{i\phi}|1_{L}\rangle,
	\quad
	\hat{\rho}_{0}=|\Phi\rangle \langle \Phi|,
	\label{logical state}
\end{align}
and present the simulated average recovery fidelities after applying the Petz recovery map in Fig.~\ref{fig6}. The average fidelity of the JBQ code after recovery exceeds both reference break-even fidelities, given by the average fidelities of an unprotected bosonic qubit encoded in ${|0\rangle, |1\rangle}$ and an unprotected two-level qubit encoded in ${|g\rangle, |e\rangle}$. Here, $|g\rangle$ and $|e\rangle$ denote the ground and excited states of the two-level qubit, respectively. Exceeding both benchmarks demonstrates an improvement over either unprotected reference. We further compare the JBQ code with previously proposed hybrid bosonic–qubit encodings under the same noise model. For the parameters considered, the JBQ code achieves substantially higher average recovery fidelity than these reference hybrid encodings.
	\begin{figure}
	\centering
	\includegraphics[scale=0.5]{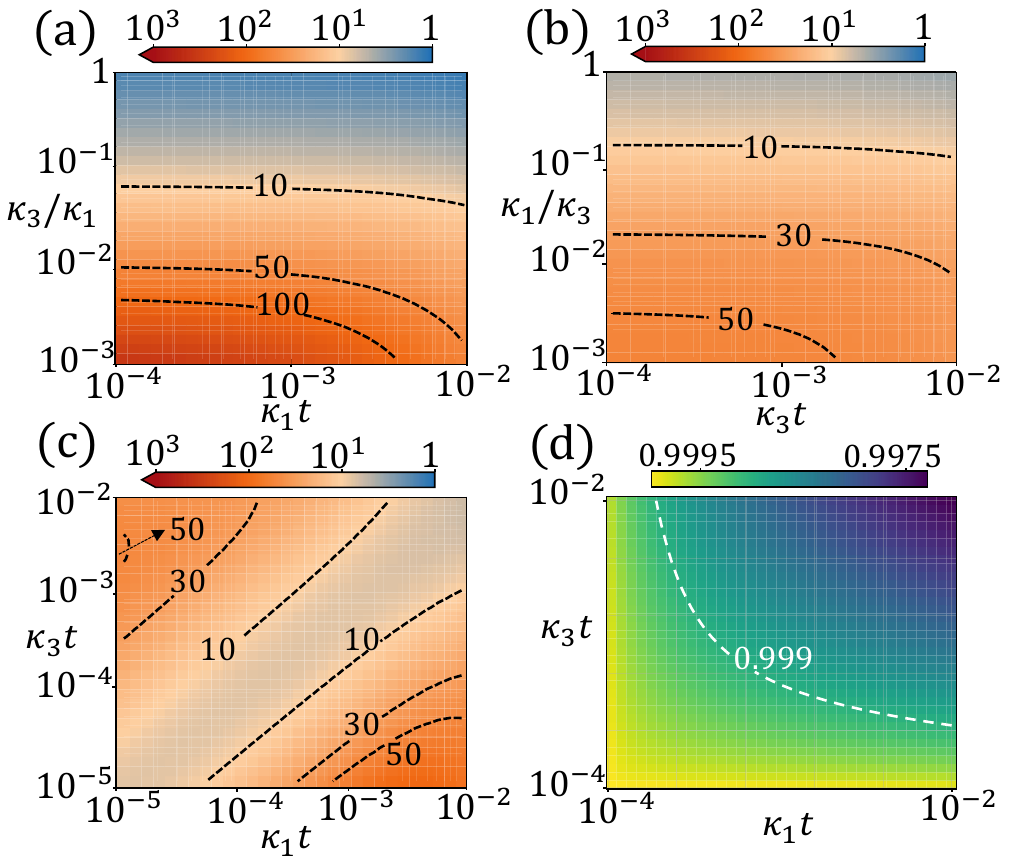}
	\caption{(a) Gain relative to the bosonic break-even point under asymmetric dissipation probabilities. The single-photon loss and dephasing rates are fixed at $\kappa_{1}$ and $\kappa_{2}=0.01\kappa_{1}$, respectively, while the qubit relaxation and dephasing rates are varied with $\kappa_{4}=\kappa_{3}$. (b) Gain relative to the qubit break-even point under asymmetric dissipation probabilities. The qubit relaxation and dephasing rates are fixed at $\kappa_{3}=\kappa_{4}$, while the single-photon loss and dephasing rates are varied with $\kappa_{2}=0.01\kappa_{1}$. (c) Gain relative to the hybrid reference encoding under asymmetric dissipation probabilities. The gain is evaluated by simultaneously varying the single-photon loss and dephasing rates, as well as the qubit relaxation and dephasing rates. The dissipation probabilities (qubit relaxation and qubit dephasing) of qubit 1 and qubit 2 are assumed to be identical throughout. (d) Average recovery fidelities of the JBQ code after applying the Petz recovery map under dissipation rate mismatch between the bosonic and qubit components.
	}
	\label{fig5}
\end{figure}

In order to further evaluate the recovery capability of the JBQ code, we analyze the effect of the dissipation-rate mismatch between the bosonic and qubit components. To this end, we introduce the gain coefficient
\begin{align}
	G=\frac{1-\overline{F}_{\mathrm{ref}}}
	{1-\overline{F}_{\mathrm{JBQ}}},
\end{align}
where $\overline{F}_{\mathrm{ref}}$ denotes the average fidelity of the corresponding reference encoding, while $\overline{F}_{\mathrm{JBQ}}$ denotes the average fidelity of the JBQ code after Petz recovery.  

The variation of the gain coefficient with the dissipation probabilities of different components is shown in Figs.~\ref{fig5}(a)--\ref{fig5}(c). The results show that, when the dissipation probabilities of the bosonic and qubit components are different, the gain \(G\) of the JBQ code can exceed 100 relative to the bosonic break-even point and 50 relative to both the qubit break-even point and the hybrid reference in the respective parameter regimes. Compared with pure bosonic codes, the JBQ code enhances the error-correction gain by introducing qubit components with relatively long coherence times instead of increasing the average excitation number. As a result, the gain relative to the bosonic break-even point can exceed 100 at $\kappa_{2}t=0.01\kappa_{1}t$ and $\kappa_{1}t>0.001$. Compared with pure qubit codes, the JBQ code replaces the large qubit redundancy typically required for error correction with a high-$\maketitle{Q}$ cavity operating at a low average photon number. Under the condition $n=1,\alpha_{0}=0.5$, the corresponding gain relative to the qubit break-even point can exceed 50. In hybrid architectures, certain quantum operations rely specifically on separate control of the oscillator and qubit components~\cite{4rf7-9tfx,s5bn-z4jq}; in such cases, the gains relative to the purely bosonic and purely qubit references are particularly valuable.

Moreover, we introduce a hybrid reference encoding with the logical basis $\{|0\rangle\otimes|g\rangle, |1\rangle\otimes|e\rangle\}$, which correlates the two lowest-energy states of the oscillator with the ground and excited states of the qubit. This simple encoding serves as a structural reference for the hybrid architecture and is used to evaluate the gain shown in Fig.~\ref{fig5}(c). As shown in Figs.~\ref{fig5}(c) and \ref{fig5}(d), when the dissipation strengths of the bosonic and qubit components become increasingly unequal, the evolution is dominated by native errors in the more strongly dissipative component, such as single-photon loss $\hat{a}$ or qubit relaxation $\hat{\sigma}_{-}$, while mixed error processes contribute a relatively smaller fraction of the total error. In this regime, the JBQ code achieves higher average recovery fidelities under Petz recovery, with the gain relative to the hybrid reference encoding exceeding 50 within a certain range of dissipation strengths.

We emphasize that more specific and experimentally feasible recovery operations for the JBQ code can be designed using analytical methods and numerical optimization techniques, such as optimal control~\cite{hr5f-lvy7,Guo2025,yu2026} and machine learning~\cite{PhysRevLett.134.060601,PhysRevLett.131.050601,YJW2026}. In addition, based on the Kraus operators in Eq.~\eqref{kraus}, we construct a set of recovery maps for the JBQ code from the corresponding error states. The average fidelity of the JBQ code after applying the constructed recovery map can also exceed the break-even points of both the bosonic and qubit references. The detailed construction of the recovery map is presented in Appendix~\ref{app:C}.

\section{LOGICAL gate operation}

Owing to the qubit component of the JBQ code $|0_{L}\rangle$ and $|1_{L}\rangle$ in Eq.~\eqref{code}, the logical bit-flip operation can be implemented as $\hat{X}_{L}=-\hat{\sigma}_{x,1}\otimes \hat{\sigma}_{x,2}$. In contrast, the logical phase-flip operation depends on the Fock state component $n$ of the codeword. Taking $n=1$ as an example, the logical phase-flip operator can be constructed as
\begin{align}
	\hat{Z}_L &= -\frac{1}{2} \exp\left(-i \frac{\pi}{2} \hat{a}^\dagger \hat{a}\right) \otimes \Big( \hat{\sigma}_{z,1} \otimes \hat{I}_{2} + \hat{I}_{1}\otimes  \hat{\sigma}_{z,2} \nonumber\\
	&\quad - i \hat{\sigma}_{y,1} \otimes \hat{\sigma}_{x,2} + i \hat{\sigma}_{x,1} \otimes \hat{\sigma}_{y,2} \Big),
\end{align}
which can be implemented through a combination of DV operations and a bosonic $\pi/2$ rotation. The logical operators satisfy $\{\hat{X}_{L},\hat{Z}_L\}=0$. These operations can be realized in various quantum platforms~\cite{4rf7-9tfx,PhysRevLett.122.080502,Brenner2025}. Note that logical operations in bosonic codes generally rely on nonlinear cavity manipulations and long operation times. In contrast, the proposed JBQ code enables a hybrid implementation of logical operations, where the $\hat{X}_{L}$ and $\hat{Z}_{L}$ gates can be realized without relying on complex higher-order bosonic-qubit interactions.

In addition, we introduce entangling operations between multiple logical qubits encoded in the JBQ code, which can be implemented solely through control of the DV components. The corresponding two-logical qubit entangling gate is given by
\begin{align}
	\hat{U}_{LL}(\vartheta)=\exp\left(-i\vartheta\hat{X}_{L,1}\otimes\hat{X}_{L,2}\right).
\end{align}
where $\vartheta$ is the dimensionless interaction angle. For example, taking the initial state of two logical qubits as $|00_{L}\rangle$, the action of $\hat{U}_{LL}(\pi/4)$ is given by
\begin{align}
	\hat{U}_{LL}(\pi/4) |00_L\rangle = \frac{1}{\sqrt{2}} \left( |00_L\rangle - i |11_L\rangle \right),
\end{align}
which generates a Bell state. In an experimental implementation, the gate $\hat{U}_{LL}(\vartheta)$ can be realized by introducing ancillary qubits to mediate a four body controlled rotation. Related implementation schemes have been discussed in superconducting quantum systems~\cite{PhysRevLett.117.210505,Andersen2020}.

\section{conclusion}

In this work, we introduce a joint bosonic-qubit code, which provides a finite parameter encoding for protecting logical qubits against native errors in hybrid quantum systems. The JBQ code combines the advantages of bosonic and qubit components. On the one hand, the introduction of the qubit component ensures strict orthogonality of the codewords, enabling the simultaneous correction of single-photon loss and dephasing errors in the bosonic component. On the other hand, by properly choosing the displacement parameter $\alpha_{0}$ and the Fock state number $n$ of the bosonic component, the codewords can simultaneously correct qubit relaxation and dephasing errors in the qubit component. These features allow the JBQ code to protect against native errors in both components.

 We then analyze the effects of native errors on the logical subspace and compare the JBQ code with other encoding schemes, including purely bosonic codes, purely qubit-based codes, and hybrid codes. The results show that the error mechanism of the JBQ codewords is dominated by leakage errors. At $\kappa_{1}t=0.001$, the logical $X$ and $Z$ error probabilities are four orders of magnitude smaller than the leakage probability. In the short-time limit, the logical $X$ and $Z$ error probabilities vanish.
 
 Using Petz recovery under Markovian dissipation, we investigate the recovery performance of the JBQ code. The results show that the average fidelity after recovery exceeds the break-even points of both purely bosonic and purely qubit-based encodings and exceeds the average recovery fidelities of the previously proposed hybrid codes considered here. Considering the mismatch between the dissipation probabilities of the bosonic and qubit components, the JBQ code exhibits pronounced advantages. This work explores the cooperative advantages between bosonic redundancy and discrete qubit control, demonstrates the potential of joint bosonic-qubit systems for QEC, and suggests a promising direction for hybrid CV--DV logical qubits.

\begin{acknowledgments}
We would like to acknowledge the valuable suggestions of Dr.~Fernando Quijandría. Y.-H.C. was supported by the National Natural Science Foundation of China under Grant No. 12304390 and 12574386, the National Postdoctoral Overseas Talent Recruitment Program of China, the Fujian 100 Talents Program, and the Fujian Minjiang Scholar Program. Y.Z. was supported by the National Natural Science Foundation of China under Grant No. 12605029. Y.X. is supported by the National Natural Science Foundation of China under Grant No. 11575045 and No. 62471143, the Natural Science Funds for Distinguished Young Scholar of Fujian Province under Grant 2020J06011 and Project from Fuzhou University under Grant JG202001-2.
\end{acknowledgments}

	\appendix
	
\section{A Potential Scheme for Logical State Generation} \label{app:A}

We describe the preparation of the JBQ logical states using an effective two-qubit quantum Rabi model in a rotating frame. In units of $\hbar=1$, the two qubits couple to orthogonal cavity quadratures through
\begin{align}
	\hat{H}_{\mathrm{eff}}=&\tilde{\omega}_c\hat{a}^{\dagger}\hat{a}+\frac{\Delta_{1}}{2}\hat{\sigma}_{z,1}+\frac{\Delta_{2}}{2}\hat{\sigma}_{z,2} +g(\hat{a}+\hat{a}^{\dagger})\hat{\sigma}_{x,1}\nonumber\\
	&+ig(\hat{a}^{\dagger}-\hat{a})\hat{\sigma}_{x,2},
\end{align}
where $\tilde{\omega}_c$ is the effective cavity detuning in the chosen rotating frame, $\Delta_1$ and $\Delta_2$ are the effective qubit transition frequencies in that frame, and $g$ is the effective qubit--cavity coupling strength. 

For $\tilde{\omega}_c>0$ and $|\Delta_{1,2}|\ll\tilde{\omega}_c$, the qubit energy-splitting terms can be treated perturbatively and are temporarily neglected. Expanding the remaining Hamiltonian in the basis $\{|++\rangle_x, |+-\rangle_x, |-+\rangle_x, |--\rangle_x\}$ of $\hat{\sigma}_{x,1}\hat{\sigma}_{x,2}$ yields
\begin{align}
	\hat{H}_{1}=\tilde{\omega}_c\hat{a}^{\dagger}\hat{a}+s_{1}g(\hat{a}+\hat{a}^{\dagger})+is_{2}g(\hat{a}^{\dagger}-\hat{a}),
\end{align}
where $s_{1},s_{2}=\pm1$. After diagonalizing the Hamiltonian $\hat{H}_{1}$, the corresponding eigenstates can be obtained. Transforming back to the original basis, the eigenstates take the form
\begin{align}
	|\phi_{s_{1},s_{2}}(n)\rangle &= \hat{D}(\alpha_{s_{1},s_{2}})|n\rangle \otimes |s_{1}s_{2}\rangle_x,
\end{align}
where $\hat{D}(\beta)=\exp(\beta \hat{a}^{\dagger}-\beta^{*}\hat{a})$ is the displacement operator, $\alpha_{s_{1},s_{2}}=-g(s_{1}+is_{2})/\tilde{\omega}_c$, and $|n\rangle$ denotes the Fock state. Here, $|++\rangle_x$ corresponds to $s_{1}=s_{2}=1$.

We now construct a set of basis states from $|\phi_{s_{1},s_{2}}(n)\rangle$
\begin{align}
	\{&\frac{1}{\sqrt{2}}(|\phi_{1,-1}(n)\rangle+|\phi_{-1,1}(n)\rangle),\nonumber\\
	&\frac{1}{\sqrt{2}}(|\phi_{1,1}(n)\rangle+|\phi_{-1,-1}(n)\rangle),\nonumber\\
	&\frac{1}{\sqrt{2}}(|\phi_{1,-1}(n)\rangle-|\phi_{-1,1}(n)\rangle),\nonumber\\
	&\frac{1}{\sqrt{2}}(|\phi_{1,1}(n)\rangle-|\phi_{-1,-1}(n)\rangle)
	\}
	\label{new_basic}
\end{align}

We now reintroduce the terms $\Delta_1\hat{\sigma}_{z,1}/2$ and $\Delta_2\hat{\sigma}_{z,2}/2$ and express their sum in the basis of Eq.~\eqref{new_basic}, obtaining
\begin{widetext}
	\begin{equation}
		\hat{H}_{2} = \frac{1}{2} e^{-\vartheta} L_n(2\vartheta)
		\begin{bmatrix}
			0 & \Delta_1 e^{-i\vartheta} + \Delta_2 e^{i\vartheta} & 0 & 0 \\
			\Delta_1 e^{i\vartheta} + \Delta_2 e^{-i\vartheta} & 0 & 0 & 0 \\
			0 & 0 & 0 & -\Delta_1 e^{-i\vartheta} + \Delta_2 e^{i\vartheta} \\
			0 & 0 & -\Delta_1 e^{i\vartheta} + \Delta_2 e^{-i\vartheta} & 0
		\end{bmatrix}
	\end{equation}
\end{widetext}
where $\alpha_{0}=g/\tilde{\omega}_c$ and $\vartheta=2\alpha_{0}^2$. The above matrix can be decomposed into four independent $2\times2$ subspaces. Neglecting the trivial sub-blocks with vanishing matrix elements, the remaining two submatrices are given by
\begin{equation}
	\hat{V}_{1} = \frac{1}{2} e^{-\vartheta} L_n(2\vartheta)
	\begin{bmatrix}
		0 & \Delta_1 e^{-i\vartheta} + \Delta_2 e^{i\vartheta}\\
		\Delta_1 e^{i\vartheta} + \Delta_2 e^{-i\vartheta}&0
	\end{bmatrix},
\end{equation}
and
\begin{equation}
	\hat{V}_{2} = \frac{1}{2} e^{-\vartheta} L_n(2\vartheta)
	\begin{bmatrix}
		0 & -\Delta_1 e^{-i\vartheta} + \Delta_2 e^{i\vartheta} \\
		-\Delta_1 e^{i\vartheta} + \Delta_2 e^{-i\vartheta} & 0
	\end{bmatrix}.
\end{equation}
Next, we diagonalize the submatrices $\hat{V}_{1}$ and $\hat{V}_{2}$ to obtain the energy spectrum and corresponding eigenstates of the Hamiltonian $\hat{H}_{\mathrm{eff}}$. The eigenenergies are given by
\begin{widetext}
	\begin{align}
		E_{1}(n)&=n\tilde{\omega}_c - 2g\alpha_{0}+\frac{1}{2} e^{-\vartheta} L_n(2\vartheta) \sqrt{\Delta_1^2 + \Delta_2^2 + 2\Delta_1\Delta_2\cos(2\vartheta)},\nonumber\\
		E_{2}(n)&=n\tilde{\omega}_c - 2g\alpha_{0}+\frac{1}{2} e^{-\vartheta} L_n(2\vartheta) \sqrt{\Delta_1^2 + \Delta_2^2 - 2\Delta_1\Delta_2\cos(2\vartheta)},\nonumber\\
		E_{3}(n)&=n\tilde{\omega}_c - 2g\alpha_{0}-\frac{1}{2} e^{-\vartheta} L_n(2\vartheta) \sqrt{\Delta_1^2 + \Delta_2^2 - 2\Delta_1\Delta_2\cos(2\vartheta)},\nonumber\\
		E_{4}(n)&=n\tilde{\omega}_c - 2g\alpha_{0}-\frac{1}{2} e^{-\vartheta} L_n(2\vartheta) \sqrt{\Delta_1^2 + \Delta_2^2 + 2\Delta_1\Delta_2\cos(2\vartheta)}.
	\end{align}
\end{widetext}

The corresponding eigenstates are
\begin{widetext}
	\begin{align}
		|\Psi_{1}(n)\rangle &= \frac{1}{2} \left[ (|\phi_{1,-1}(n)\rangle+|\phi_{-1,1}(n)\rangle) + e^{-i\xi_1} (|\phi_{1,1}(n)\rangle+|\phi_{-1,-1}(n)\rangle) \right],\nonumber\\
		|\Psi_{2}(n)\rangle &= \frac{1}{2} \left[ (|\phi_{1,-1}(n)\rangle-|\phi_{-1,1}(n)\rangle) + e^{-i\xi_2} (|\phi_{1,1}(n)\rangle-|\phi_{-1,-1}(n)\rangle) \right],\nonumber\\
		|\Psi_{3}(n)\rangle &= \frac{1}{2} \left[ (|\phi_{1,-1}(n)\rangle-|\phi_{-1,1}(n)\rangle) - e^{-i\xi_2} (|\phi_{1,1}(n)\rangle-|\phi_{-1,-1}(n)\rangle) \right],\nonumber\\
		|\Psi_{4}(n)\rangle &= \frac{1}{2} \left[ (|\phi_{1,-1}(n)\rangle+|\phi_{-1,1}(n)\rangle) - e^{-i\xi_1} (|\phi_{1,1}(n)\rangle+|\phi_{-1,-1}(n)\rangle) \right],
		\label{eigenstates}
	\end{align}
\end{widetext}
where $\xi_{1,2}=\arg(\Delta_2 e^{i\vartheta}\pm\Delta_1 e^{-i\vartheta})$ denote the corresponding phase angles. When $\Delta_1=\Delta_2$ and $g\ll \tilde{\omega}_c$, the phase angles reduce to $\xi_{1,2}=0,\pi/2$. In this case, the eigenstates $|\Psi_{2}(n)\rangle$ and $|\Psi_{3}(n)\rangle$ in Eq.~\eqref{eigenstates} become
\begin{align}
	|\Psi_{2}(n)\rangle &= \frac{1}{2} \left[ (|\phi_{1,-1}(n)\rangle-|\phi_{-1,1}(n)\rangle) \right. \nonumber\\
	&\quad \left. -i (|\phi_{1,1}(n)\rangle-|\phi_{-1,-1}(n)\rangle) \right], \\
	|\Psi_{3}(n)\rangle &= \frac{1}{2} \left[ (|\phi_{1,-1}(n)\rangle-|\phi_{-1,1}(n)\rangle) \right. \nonumber\\
	&\quad \left. +i (|\phi_{1,1}(n)\rangle-|\phi_{-1,-1}(n)\rangle) \right].
\end{align}
These states have the same form as the JBQ codewords defined in Eq.~\eqref{code}, with $|\Psi_{2}(n)\rangle=|0_{L}\rangle$ and $|\Psi_{3}(n)\rangle=|1_{L}\rangle$.  However, under the above conditions, the displacement amplitude $\alpha_0$ in the eigenstates $|\Psi_{2}(n)\rangle$ and $|\Psi_{3}(n)\rangle$ cannot reach the Laguerre zeros shown in Fig.~\ref{fig1} of the main text. For state preparation, we add two control terms in the same rotating frame. The total effective Hamiltonian is $\hat{H}_{\mathrm{eff}}(t)=\hat{H}_{\mathrm{eff}}+\hat{H}_{d1}(t)+\hat{H}_{d2}(t)$, with
\begin{align}
	\hat{H}_{d1}(t)&=\Omega_{1}(t)\cos{(\omega_{d}t+\phi_{1})}(\hat{a}+\hat{a}^{\dagger})\hat{\sigma}_{x,1},\nonumber\\
	\hat{H}_{d2}(t)&=\Omega_{2}(t)\cos{(\omega_{d}t+\phi_{2})}i(\hat{a}-\hat{a}^{\dagger})\hat{\sigma}_{x,2},
	\label{driving}
\end{align}
where $\omega_d$ is the angular modulation frequency of the effective couplings in this frame, and $\Omega_i(t)$ and $\phi_i$ are the control envelope and phase for qubit $i$. 

To drive the displacement amplitude $\alpha_0$ of the states $|0_{L}\rangle$ and $|1_{L}\rangle$ from the small-displacement regime to the corresponding Laguerre zeros within a finite time, the control envelopes $\Omega_1(t)$ and $\Omega_2(t)$ must be properly designed. Here, we employ deep reinforcement learning (DRL) to optimize the driving protocol and achieve this goal~\cite{YJW2026}. Specifically, the total evolution time $T$ is discretized into $K$ time steps, and in each episode the driving amplitudes are parameterized by the sequences $\Omega_{i}=\{\Omega_{i}(t_{1}),\Omega_{i}(t_{2}),\ldots,\Omega_{i}(t_{K})\}$. To satisfy realistic experimental constraints, we impose the boundary conditions $\Omega_{i}(t_{1})=\Omega_{i}(t_{K})=0$, ensuring that the control Hamiltonians vanish at the beginning ($t=0$) and end ($t=T$) of the evolution. Meanwhile, the driving frequency $\omega_{d}$ and phases $\phi_{i}$ are taken to be time independent throughout the evolution.

\begin{figure}
	\centering
	\includegraphics[scale=0.52]{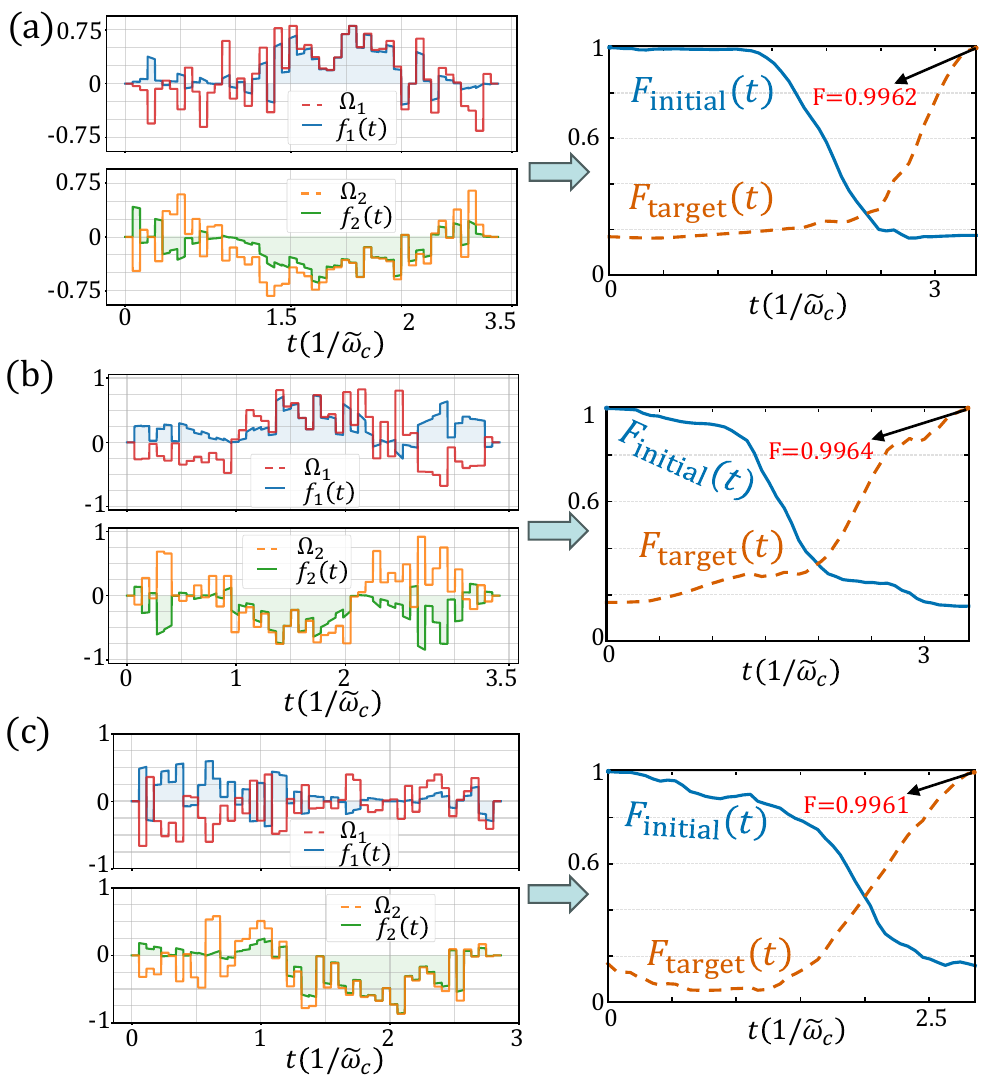}
	\caption{Panels (a)--(c) show the preparation of $|0_{L}\rangle$, $|1_{L}\rangle$, and $(|0_{L}\rangle+|1_{L}\rangle)/\sqrt{2}$ with $n=1$ and $\alpha_{0}=0.5$, respectively. The left panels show the optimized driving amplitudes $\Omega_{i}$ and the corresponding driving waveforms $f_{i}(t)=\Omega_{i}(t)\cos(\omega_{d}t+\phi_{i})$ in Eq.~\eqref{driving}, while the right panels show the time evolution of the state from the initial state to the target state under the corresponding drivings. The parameters are chosen as $\Delta_{1}=\Delta_{2}=0.05\tilde{\omega}_c$ and $g=0.01\tilde{\omega}_c$ for the Hamiltonian $\hat{H}_{\mathrm{eff}}$, with the total evolution divided into $K=50$ time steps.}
	\label{fig4}
\end{figure}

We train the system to prepare the states $|0_{L}\rangle$, $|1_{L}\rangle$, and $(|0_{L}\rangle+|1_{L}\rangle)/\sqrt{2}$ with $n=1$ and $\alpha_{0}=0.5$. The corresponding DRL-optimized driving waveforms are shown in Fig.~\ref{fig4}. The fidelities between the evolved state $|\Phi(T)\rangle$ and both the initial state and target state during the time evolution are also presented in Fig.~\ref{fig4}. The results demonstrate that high-fidelity preparation of the logical states can be achieved within a short evolution time, with the final fidelity exceeding $0.996$. The above protocol can be implemented on current quantum platforms~\cite{Campagne-Ibarcq2020,Fluhmann2019,PhysRevLett.122.080502}, demonstrating the experimental feasibility of the JBQ codewords.

\section{Detailed Calculations of the KL Conditions and Logical Errors } \label{app:B}

\begin{table}[t] 
	\centering
	\small 
	\caption{Analytical expressions of logical codewords for various quantum codes.}
	\label{table}
	\renewcommand{\arraystretch}{1.8} 
	\setlength{\tabcolsep}{4pt} 
	
	\begin{tabularx}{\columnwidth}{l X X} 
		\toprule
		Code Type & $|0_L\rangle$ & $|1_L\rangle$\\
		\midrule
		2-Legged Cat & $\mathcal{N}_{2,0}(|\alpha\rangle+|-\alpha\rangle)$ & $\mathcal{N}_{2,1}(|\alpha\rangle-|-\alpha\rangle)$ \\ 
		
		4-Legged Cat~\cite{mirrahimi2014dynamically} & $\mathcal{N}_{4,0}(|\alpha\rangle+|-\alpha\rangle+|i\alpha\rangle+|-i\alpha\rangle)$ & $\mathcal{N}_{4,1}(|\alpha\rangle+|-\alpha\rangle-|i\alpha\rangle-|-i\alpha\rangle)$ \\
		
		2-Qubit Repetition & $|00\rangle$ & $|11\rangle$ \\
		
		1C1Q~\cite{cho2026autonomous} & $|-\alpha\rangle \otimes |-\rangle_{x}$ & $|\alpha\rangle \otimes |+\rangle_{x}$ \\
		
		1CAT1Q~\cite{PRXQuantum.5.030322} & $\mathcal{N}_{2,0}(|\alpha\rangle+|-\alpha\rangle) \otimes |+\rangle_{x}$ & $\mathcal{N}'_{2,0}(|i\alpha\rangle+|-i\alpha\rangle) \otimes |-\rangle_{x}$ \\
		\bottomrule
	\end{tabularx}
	
	\vspace{4pt}
	\parbox{\columnwidth}{\footnotesize
		\textit{Note:} Here, $\mathcal{N}_{m,n}$ denotes the normalization constant of the corresponding cat state superposition. In Ref.~\cite{PRXQuantum.5.030322}, the discrete variable component of the logical state is encoded in a single-photon. For notational consistency, we replace it with a two-level qubit representation and consider only the codeword structure.
	}
\end{table}

In this appendix, we present a detailed error analysis of all codewords discussed in the main text. The explicit forms of the other codewords considered in this work are summarized in Table~\ref{table}. For the bosonic mode, the dominant error mechanisms are single-photon loss $\hat{a}$ and dephasing $\hat{a}^\dagger\hat{a}$, as described by Eq.~\eqref{master} in the main text. Accordingly, we consider the corresponding Kraus operators and error sets for bosonic encoding to be
\begin{align}
		\hat{A}_{\mathrm{B}1} &\approx \sqrt{\kappa_1 \tau} \hat{a},\quad	\hat{A}_{\mathrm{B}2} \approx \sqrt{\kappa_2 \tau} \hat{a}^\dagger \hat{a}, \nonumber\\
		\hat{A}_{\mathrm{B}3} &\approx \hat{I} - \tau \left( \frac{\kappa_1}{2} \hat{a}^\dagger \hat{a} + \frac{\kappa_2}{2} (\hat{a}^\dagger \hat{a})^2 \right), \nonumber\\
		\mathcal{E_{\mathrm{B}}} &= \{\hat{I}, \hat{a}, \hat{a}^\dagger\hat{a},(\hat{a}^\dagger \hat{a})^{2}\}.
		\label{bosonic_error}
\end{align}
Similarly, the corresponding Kraus operators and error sets for qubit encodings can be obtained as
\begin{align}
	\hat{A}_{\mathrm{Q}1} &\approx \sqrt{\kappa_3 \tau} \hat{\sigma}_{-},\quad	\hat{A}_{\mathrm{Q}2} \approx \sqrt{\kappa_4 \tau} \hat{\sigma}_{z}, \nonumber\\
	\hat{A}_{\mathrm{Q}3} &\approx \hat{I} - \tau \left(\frac{\kappa_3}{2} \hat{\sigma}_{+}\hat{\sigma}_{-} + \frac{\kappa_4}{2} \hat{I} \right)\nonumber\\
	\mathcal{E_{\mathrm{Q}}} &= \{\hat{I}, \hat{\sigma}_{-}, \hat{\sigma}_{z}\}.
	\label{qubit_error}
\end{align}
For the hybrid codes, the Kraus operators and error sets are chosen to be consistent with the error channels considered in the main text.

For the bosonic codes considered here, the nonzero KL matrix elements follow from the error set in Eq.~\eqref{bosonic_error}.
For the two-component cat code: 
\begin{align} 
	&\langle 0_{L} | \hat{a} | 1_{L} \rangle = \alpha \sqrt{\frac{1 + e^{-2|\alpha|^2}}{1 - e^{-2|\alpha|^2}}}, \nonumber\\ 
	&\langle 0_L | \hat{a}^\dagger \hat{a} | 0_L \rangle - \langle 1_L | \hat{a}^\dagger \hat{a} | 1_L \rangle = -\frac{2|\alpha|^2}{\sinh(2|\alpha|^2)}, \nonumber\\ 
	&\langle 0_L | (\hat{a}^\dagger\hat{a})^2 | 0_L \rangle - \langle 1_L | (\hat{a}^\dagger\hat{a})^2 | 1_L \rangle = -\frac{2|\alpha|^2}{\sinh(2|\alpha|^2)}, \nonumber\\ 
	&\langle 0_L | \hat{a}(\hat{a}^\dagger\hat{a}) | 1_L \rangle = \alpha \left( |\alpha|^2 \sqrt{\tanh(|\alpha|^2)} + \sqrt{\coth(|\alpha|^2)} \right), \nonumber\\ 
	&\langle 0_L | \hat{a}(\hat{a}^\dagger\hat{a})^2 | 1_L \rangle = \alpha \Big[ (|\alpha|^4 + 1)\sqrt{\coth(|\alpha|^2)} \nonumber\\ 
	&\quad + 3|\alpha|^2\sqrt{\tanh(|\alpha|^2)} \Big], \nonumber\\ 
	&\langle 0_L | (\hat{a}^\dagger\hat{a})^3 | 0_L \rangle - \langle 1_L | (\hat{a}^\dagger\hat{a})^3 | 1_L \rangle = -\frac{2(|\alpha|^6 + |\alpha|^2)}{\sinh(2|\alpha|^2)}, \nonumber\\ 
	&\langle 0_L | (\hat{a}^\dagger\hat{a})^4 | 0_L \rangle - \langle 1_L | (\hat{a}^\dagger\hat{a})^4 | 1_L \rangle = -\frac{2(6|\alpha|^6 + |\alpha|^2)}{\sinh(2|\alpha|^2)}. 
\end{align}

 For the four-component cat code: 
\begin{widetext}
	\begin{align} 
		\langle 0_L | \hat{a}^\dagger\hat{a} | 0_L \rangle - \langle 1_L | \hat{a}^\dagger\hat{a} | 1_L \rangle &= -2|\alpha|^2 \frac{\sinh(|\alpha|^2) \cos(|\alpha|^2) + \cosh(|\alpha|^2) \sin(|\alpha|^2)}{\cosh^2(|\alpha|^2) - \cos^2(|\alpha|^2)}, \nonumber\\ 
		\langle 0_L | (\hat{a}^\dagger\hat{a})^2 | 0_L \rangle - \langle 1_L | (\hat{a}^\dagger\hat{a})^2 | 1_L \rangle &= -2|\alpha|^2 \frac{2|\alpha|^2 \cosh(|\alpha|^2) \cos(|\alpha|^2) + \sinh(|\alpha|^2) \cos(|\alpha|^2) + \cosh(|\alpha|^2) \sin(|\alpha|^2)}{\cosh^2(|\alpha|^2) - \cos^2(|\alpha|^2)}, \nonumber\\ 
		\langle 0_L | (\hat{a}^\dagger\hat{a})^3 | 0_L \rangle - \langle 1_L | (\hat{a}^\dagger\hat{a})^3 | 1_L \rangle &= \frac{-2|\alpha|^2}{\cosh^2(|\alpha|^2) - \cos^2(|\alpha|^2)} \Bigg[ |\alpha|^4 (\sinh(|\alpha|^2) \cos(|\alpha|^2) - \cosh(|\alpha|^2) \sin(|\alpha|^2)) \nonumber\\ 
		&\quad + 6|\alpha|^2 \cosh(|\alpha|^2) \cos(|\alpha|^2) + (\sinh(|\alpha|^2) \cos(|\alpha|^2) + \cosh(|\alpha|^2) \sin(|\alpha|^2)) \Bigg], \nonumber\\ 
		\langle 0_L | (\hat{a}^\dagger\hat{a})^4 | 0_L \rangle - \langle 1_L | (\hat{a}^\dagger\hat{a})^4 | 1_L \rangle &= \frac{-2|\alpha|^2}{\cosh^2(|\alpha|^2) - \cos^2(|\alpha|^2)} \Bigg[ -6|\alpha|^4 (\cosh(|\alpha|^2) \sin(|\alpha|^2) - \sinh(|\alpha|^2) \cos(|\alpha|^2)) \nonumber\\ 
		&\quad + 14|\alpha|^2 \cosh(|\alpha|^2) \cos(|\alpha|^2) + (\sinh(|\alpha|^2) \cos(|\alpha|^2) + \cosh(|\alpha|^2) \sin(|\alpha|^2)) \Bigg]. 
	\end{align}
\end{widetext}

For the hybrid coding structure, we temporarily ignore the fact that errors may occur simultaneously in multiple physical components constituting a logical qubit. Based on the bosonic and qubit error sets defined above, the corresponding nonzero KL matrix elements are given below. For the 1C1Q code:
\begin{align}
&\langle 0_L | \hat{a} | 0_L \rangle - \langle 1_L | \hat{a} | 1_L \rangle = -2\alpha,\nonumber\\ 
&\langle 0_L | \hat{a} \hat{a}^\dagger \hat{a} | 0_L \rangle - \langle 1_L | \hat{a} \hat{a}^\dagger \hat{a} | 1_L \rangle = -2\alpha(|\alpha|^2 + 1),\nonumber\\ 
&\langle 0_L | \hat{a}(\hat{a}^\dagger \hat{a})^2 | 0_L \rangle - \langle 1_L | \hat{a}(\hat{a}^\dagger \hat{a})^2 | 1_L \rangle = -2\alpha(|\alpha|^4 + 3|\alpha|^2 + 1),\nonumber\\ 
&\langle 0_L | \hat{\sigma}_{-,1} | 1_L \rangle = \frac{1}{2} e^{-2|\alpha|^2},\nonumber\\ 
&\langle 0_L | \hat{\sigma}_{-,1} | 0_L \rangle - \langle 1_L | \hat{\sigma}_{-,1} | 1_L \rangle = -1,\nonumber\\ 
&\langle 0_L | \hat{\sigma}_{z,1} | 1_L \rangle = e^{-2|\alpha|^2}.
\end{align}
For the 1CAT1Q code:
\begin{align}
	&\langle 0_L | \hat{\sigma}_{-,1} | 1_L \rangle = - \frac{e^{-|\alpha|^2}\cos(|\alpha|^2)}{1+e^{-2|\alpha|^2}},\nonumber\\
	&\langle 0_L | \hat{\sigma}_{-,1} | 0_L \rangle - \langle 1_L | \hat{\sigma}_{-,1} | 1_L \rangle = 1,\nonumber\\
	&\langle 0_L | \hat{\sigma}_{z,1} | 1_L \rangle = \frac{2e^{-|\alpha|^2}\cos(|\alpha|^2)}{1+e^{-2|\alpha|^2}}.
\end{align}
Therefore, as shown in Fig.~\ref{fig2}, none of the other codewords considered in this work can completely correct all the error channels acting on a constituent physical component of a logical qubit with finite resources. By contrast, the JBQ code achieves complete correction of all the considered error channels and thus exhibits superior error correction performance.   

Next, using Eq.~\eqref{logical_error}, we evaluate the logical error and leakage probabilities of the above codewords under the action of the corresponding Kraus operators. For the two-component cat code: 
\begin{align}
	P_X &= \frac{1}{2} \kappa_1 \tau |\alpha|^2 \big( \tanh|\alpha|^2 + \coth|\alpha|^2 \big), \nonumber\\
	P_Z &= \frac{|\alpha|^2}{\sinh^2(2|\alpha|^2)} \left[ \kappa_1 \tau + \kappa_2 \tau |\alpha|^2 + \frac{\tau^2}{4}(\kappa_1 + \kappa_2)^2 |\alpha|^2 \right], \nonumber\\
	P_{\text{leak}} &= 1 - \frac{1}{2} \Bigg[ \kappa_1 \tau |\alpha|^2 \tanh|\alpha|^2 + \kappa_2 \tau |\alpha|^4 \tanh^2|\alpha|^2 + E_0^2 \nonumber\\
	&\quad + \kappa_1 \tau |\alpha|^2 \coth|\alpha|^2 + \kappa_2 \tau |\alpha|^4 \coth^2|\alpha|^2 + E_1^2 \Bigg].
\end{align}
Here $x=|\alpha|^2$, $m_0=x\tanh x$, and $m_1=x\coth x$.
The diagonal no-jump amplitudes of the even and odd cat states are
\begin{align*}
 E_j &= \langle j_L|\hat{A}_{\mathrm{B}3}|j_L\rangle \\
 &\simeq 1-\frac{\tau}{2}\big[(\kappa_1+\kappa_2)m_j+\kappa_2 x^2\big],
 \qquad j=0,1 .
\end{align*}
For the four-component cat code:
\begin{widetext}
	\begin{align} 
		P_X &= 0, \nonumber\\
		P_Z &= \kappa_2 \tau |\alpha|^4 \left( \frac{\sinh(|\alpha|^2) \cos(|\alpha|^2) + \cosh(|\alpha|^2) \sin(|\alpha|^2)}{\cosh^2(|\alpha|^2) - \cos^2(|\alpha|^2)} \right)^2 \nonumber\\
		&\quad + \frac{\tau^2 |\alpha|^4}{4} \left( \frac{(\kappa_1 + \kappa_2)\big(\sinh(|\alpha|^2) \cos(|\alpha|^2) + \cosh(|\alpha|^2) \sin(|\alpha|^2)\big) + 2\kappa_2 |\alpha|^2 \cosh(|\alpha|^2) \cos(|\alpha|^2)}{\cosh^2(|\alpha|^2) - \cos^2(|\alpha|^2)} \right)^2, \nonumber\\
		P_{\text{leak}} &= 1 - \frac{1}{2} \Bigg\{ \kappa_2 \tau |\alpha|^4 \left( \frac{\sinh(|\alpha|^2) - \sin(|\alpha|^2)}{\cosh(|\alpha|^2) + \cos(|\alpha|^2)} \right)^2 \nonumber\\
		&\quad + \left[ 1 - \frac{\tau}{2} \frac{(\kappa_1 + \kappa_2)|\alpha|^2(\sinh(|\alpha|^2) - \sin(|\alpha|^2)) + \kappa_2 |\alpha|^4(\cosh(|\alpha|^2) - \cos(|\alpha|^2))}{\cosh(|\alpha|^2) + \cos(|\alpha|^2)} \right]^2 \nonumber\\
		&\quad + \kappa_2 \tau |\alpha|^4 \left( \frac{\sinh(|\alpha|^2) + \sin(|\alpha|^2)}{\cosh(|\alpha|^2) - \cos(|\alpha|^2)} \right)^2 \nonumber\\
		&\quad + \left[ 1 - \frac{\tau}{2} \frac{(\kappa_1 + \kappa_2)|\alpha|^2(\sinh(|\alpha|^2) + \sin(|\alpha|^2)) + \kappa_2 |\alpha|^4(\cosh(|\alpha|^2) + \cos(|\alpha|^2))}{\cosh(|\alpha|^2) - \cos(|\alpha|^2)} \right]^2 \Bigg\}.
	\end{align}
\end{widetext}
For the 1C1Q code:
\begin{align}
	P_X &= e^{-4|\alpha|^2} \left( \frac{\kappa_3 \tau}{4} + \kappa_4 \tau + \frac{\kappa_3^2 \tau^2}{16} \right), \nonumber\\
	P_Z &= \kappa_1 \tau |\alpha|^2 + \frac{\kappa_3 \tau}{4}, \nonumber\\
	P_{\text{leak}} &= 1 - \Bigg[ \kappa_1 \tau |\alpha|^2 + \kappa_2 \tau |\alpha|^4 + \frac{\kappa_3 \tau}{4} + E^2 \nonumber\\
	&\quad + \left( \frac{\kappa_3 \tau}{4} + \kappa_4 \tau + \frac{\kappa_3^2 \tau^2}{16} \right) e^{-4|\alpha|^2} \Bigg].
\end{align}
For either 1C1Q codeword, the diagonal no-jump amplitude is
\begin{align*}
 E &\simeq 1-\frac{\tau}{2}\big[(\kappa_1+\kappa_2)x
 +\kappa_2 x^2+\kappa_3/2+\kappa_4\big].
\end{align*}
For the 1CAT1Q code:
\begin{align}
	P_X &= S^2 \left( \frac{\kappa_3 \tau}{4} + \kappa_4 \tau + \frac{\kappa_3^2 \tau^2}{16} \right), \nonumber\\
	P_Z &= \frac{1}{4} \kappa_3 \tau (1 + S^2), \nonumber\\
	P_{\text{leak}} &= 1 - \Bigg[ \kappa_2 \tau \bar{n}^2 + \frac{\kappa_3 \tau}{4}(1 + S^2) + \kappa_4 \tau S^2 \nonumber\\
	&\quad + E_{\mathrm{cat}}^2 + \frac{\kappa_3^2 \tau^2}{16} S^2 \Bigg], \nonumber\\
	&S = \frac{2 e^{-|\alpha|^2} \cos(|\alpha|^2)}{1 + e^{-2|\alpha|^2}}.
\end{align}

Here $\bar n=x\tanh x$ and the common diagonal no-jump amplitude
for the two 1CAT1Q codewords is
\begin{align*}
 E_{\mathrm{cat}} &\simeq 1-\frac{\tau}{2}\big[(\kappa_1+\kappa_2)\bar n
 +\kappa_2 x^2+\kappa_3/2+\kappa_4\big].
\end{align*}
For the JBQ code, the combination of the qubit component and the Laguerre-zero condition of the bosonic parameters ensures that both the logical $X$ and logical $Z$ error probabilities are zero within the short-time approximation. Therefore, the only remaining error channel is leakage, whose probability is given by
\begin{align}
	P_{\text{leak}} &= 1 - \Bigg[ \kappa_2 \tau (n + |\alpha_1|^2)^2 \nonumber\\
	&\quad + \bigg( 1 - \frac{\tau}{2} \Big[ \kappa_1 (n+|\alpha_1|^2) + \kappa_3 + 2\kappa_4 \nonumber\\
	&\qquad + \kappa_2 (n^2 + (4n+1)|\alpha_1|^2 + |\alpha_1|^4) \Big] \bigg)^2 \Bigg].
\end{align}
Therefore, compared with the other codewords considered in this paper, the JBQ code exhibits a more pronounced error-bias characteristic and only needs to deal with leakage errors in the short-time approximation.

\section{Construction of Recovery Maps from Reconstructed Error States} \label{app:C}

We first consider the Kraus operators in Eq.~\eqref{kraus} and the logical code space spanned by $\{|0_{L}\rangle,|1_{L}\rangle\}$. For each Kraus operator $\hat{A}_{\mu}(t)$, we define the corresponding error states as
\begin{align}
	|e_{\mu,a}(t)\rangle=\hat{A}_{\mu}(t)|a_{L}\rangle, \quad a=0,1 ,
\end{align}
where the index $\mu$ labels the Kraus operators. Based on these error states, the Gram matrix is defined as
\begin{align}
	G_{\mu a,\nu b}(t)
	=
	\langle e_{\mu,a}(t)|e_{\nu,b}(t)\rangle
	=
	\langle a_{L}|\hat{A}_{\mu}^{\dagger}(t)\hat{A}_{\nu}(t)|b_{L}\rangle .
\end{align}
Here, the composite index $(\mu,a)$ specifies both the error process and the logical basis state.
\begin{figure}
	\centering
	\includegraphics[scale=0.71]{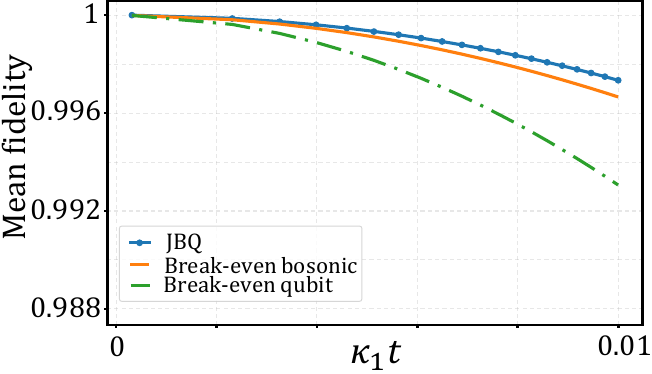}
	\caption{Average fidelity of the JBQ code after applying the constructed recovery map, exceeding the break-even fidelities of both the unprotected bosonic and qubit references. The parameters are chosen as $\alpha_{0}=0.5$ for the JBQ code with $n=1$. The decay parameters are set to $\kappa_{2}t=0.01\kappa_{1}t$, $\kappa_{3}t=0.1\kappa_{1}t$, and $\kappa_{4}t=\kappa_{1}t$. }
	\label{fig7}
\end{figure}
To simplify the construction and preserve the logical pair structure of the recovery operations, we first introduce the averaged Gram matrix
\begin{align}
	g_{\mu\nu}(t)
	=
	\frac{1}{2}
	\sum_{a=0,1}
	\langle e_{\mu,a}(t)|e_{\nu,a}(t)\rangle .
\end{align}
Since the averaged Gram matrix is constructed from inner products of the original error states, it is Hermitian and positive semidefinite. It can therefore be diagonalized as
\begin{align}
	g(t)=U\Lambda U^{\dagger},
\end{align}
where $\Lambda=\mathrm{diag}(\lambda_{1},\lambda_{2},\ldots)$ is a diagonal matrix with nonnegative eigenvalues, and $U=(u^{(1)},u^{(2)},\ldots)$ is a unitary matrix whose columns are the corresponding eigenvectors. Each eigenvector $u^{(n)}$ specifies a coherent linear combination of the original Kraus error operators, while the eigenvalue $\lambda_n$ gives the weight of this error mode. To reduce the number of recovery operators, we select the error combinations $u^{(n)}$ according to their weights $\lambda_n$. Specifically, we retain only those modes satisfying
\begin{align}
	\lambda_k > \eta \lambda_{\max},
\end{align}
where $\eta$ is a dimensionless cutoff parameter and $\lambda_{\max}$ is the largest eigenvalue of the averaged Gram matrix. Therefore, the $k$-th effective error combination can be written as
\begin{align}
	\hat{F}_k(t)=\sum_{\mu} U_{\mu k}(t) \hat{A}_{\mu}(t),
\end{align}
so that its action on the logical states gives
\begin{align}
	|w_{k,a}(t)\rangle
	=
	\lambda_k^{-1/2}
	\hat{F}_k(t)|a_L\rangle,
	\qquad a=0,1.
\end{align}
After this procedure, each retained index $k$ labels an effective error combination. The diagonalization of the averaged Gram matrix orthogonalizes different effective error combinations in the averaged sense. For a fixed $k$, however, the two logical branches $|w_{k,0}(t)\rangle$ and $|w_{k,1}(t)\rangle$ are not guaranteed to be orthogonal, so that $\langle w_{k,1}(t)|w_{k,0}(t)\rangle$ can remain finite. Therefore, we reconstruct the full Gram matrix from the states $|w_{k,a}(t)\rangle$,
\begin{align}
	G'_{ka,lb}(t)
	=
	\langle w_{k,a}(t)|w_{l,b}(t)\rangle .
\end{align}
We then apply Löwdin orthogonalization and define
\begin{align}
	|q_{k,a}(t)\rangle
	=
	\sum_{l,b}
	|w_{l,b}(t)\rangle
	\left[G'^{-1/2}(t)\right]_{lb,ka}.
\end{align}
This procedure yields the reconstructed error states, which satisfy
\begin{align}
	\langle q_{k,a}(t)|q_{l,b}(t)\rangle
	=
	\delta_{kl}\delta_{ab}.
\end{align}

Based on the reconstructed error states, the recovery operator associated with each effective error combination $k$ is defined as
\begin{align}
	\hat{R}_{k}(t)
	=
	|0_{L}\rangle \langle q_{k,0}(t)|
	+
	|1_{L}\rangle \langle q_{k,1}(t)| .
\end{align}
The projector onto the recoverable error subspace is then given by
\begin{align}
	\hat{P}_{1}(t)
	&=
	\sum_{k}\hat{R}^{\dagger}_{k}(t)\hat{R}_{k}(t)
	\nonumber\\
	&=
	\sum_{k}
	\left[
	|q_{k,0}(t)\rangle \langle q_{k,0}(t)|
	+
	|q_{k,1}(t)\rangle \langle q_{k,1}(t)|
	\right] .
\end{align}
The recovery operators $\hat{R}_k(t)$ act only on the recoverable error subspace. To make the recovery map trace preserving, we introduce the complementary projector
\begin{align}
	\hat{P}_{2}(t)=\hat{I}-\hat{P}_{1}(t).
\end{align}
States with support in this complementary subspace are mapped to the maximally mixed state in the code space, $\hat{\Pi}_{\mathcal C}/2$. The full recovery map is therefore defined as
\begin{align}
	\mathcal{R}(\cdot)
	=
	\sum_{k}
	\hat{R}_{k}(t)(\cdot)\hat{R}^{\dagger}_{k}(t)
	+
	\mathrm{Tr}\!\left[\hat{P}_{2}(t)(\cdot)\right]
	\frac{\hat{\Pi}_{\mathcal C}}{2}.
\end{align}
By construction, this map is completely positive and trace preserving. We consider the initial state in Eq.~\eqref{logical state} and compute the average recovery fidelity after applying the recovery map $\mathcal{R}(\cdot)$. The results are shown in Fig.~\ref{fig7}. The numerical simulations show that the average fidelity of the JBQ code exceeds the break-even points of both the bosonic and qubit systems, demonstrating the effectiveness of the constructed recovery map.

\bibliography{reference}

\end{document}